\documentclass[fleqn,10pt]{JLA_article}

\usepackage[english]{babel}
\usepackage{array}
\usepackage{booktabs}
\usepackage{tabularx}
\usepackage{float}
\let\cite\parencite
\AtBeginBibliography{\footnotesize}
\graphicspath{{figures/}}

\hypersetup{hidelinks,colorlinks,breaklinks=true,urlcolor=color2,citecolor=color1,linkcolor=color1,bookmarksopen=false,pdftitle={When Was the Design Decided? A Provenance Test for Human-Centred Learning Analytics},pdfauthor={Anna Wróblewska and Filip Kucia}}

\PaperTitle{When Was the Design Decided?\\
A Provenance Test for Human-Centred Learning Analytics}

\Authors{Anna Wróblewska\textsuperscript{1} and Filip Kucia\textsuperscript{2}}
\affiliation{Faculty of Mathematics and Information Science, Warsaw University of Technology, Koszykowa 75, 00-662 Warsaw, Poland}
\affiliation{\textsuperscript{1}Corresponding author. Email: \href{mailto:anna.wroblewska1@pw.edu.pl}{anna.wroblewska1@pw.edu.pl}. ORCID: \href{https://orcid.org/0000-0002-3407-7570}{0000-0002-3407-7570}.}
\affiliation{\textsuperscript{2}Email: \href{mailto:filip.kucia.dokt@pw.edu.pl}{filip.kucia.dokt@pw.edu.pl}. ORCID: \href{https://orcid.org/0009-0005-8473-1402}{0009-0005-8473-1402}.}


\Accepted{25 November 2026}

\Notesname{Notes for Practice}

\note{Identify decisions open to stakeholder input and those constrained by platforms, institutional requirements or earlier decisions. Report these constraints to clarify the scope of participation.}

\note{Explicitly link success measures to intended learning outcomes. Where administrative or behavioural indicators are used as proxies, examine and document their relationship to educational objectives.}

\note{In systems incorporating generative AI, involve educators in defining ranking or reward criteria to support alignment with pedagogical objectives.}

\note{Use a decision provenance statement to record when decisions were made, who decided, what stakeholder input changed, and who could refuse or halt deployment.}

\Abstract{Published accounts of human-centred learning analytics rarely clarify which design decisions stakeholders could shape. We harvested 909 records from LAK proceedings and the Journal of Learning Analytics (2019-2026, as available at harvest). After removing one catalogue record, a reproducible text filter identified 56 candidates among 908 records; blind screening of 50 rejected records found no additional title/abstract claims. Using LLM-assisted coding with targeted human verification, we analysed 31 articles in full text for two design commitments: the measure of success (C5) and decision-making authority and veto (C7). Only four articles defined success in terms of an intended learning outcome, while ten were coded as having no identified success measure. Deployment authority was coded as unreported in 14 articles and attributed to researchers in 6. Two articles were coded as reporting stakeholder-induced reversals, although their attribution to specific commitments requires interpretation. Two API models agreed on 70.2\% of coding judgements but only 36.3-42.2\% with the primary coding; differences in coding instructions limit interpretation. We propose design principles and a concise \emph{decision provenance} statement to clarify the scope of reported stakeholder authority.}

\begin{document}
\flushbottom
\maketitle
\thispagestyle{fancy}

\section{Introduction}

Since the term was introduced, human-centred learning analytics (HCLA) has become a standard commitment in the field: stakeholders should be involved in designing the systems that analyse them \cite{buckinghamshum2019hcla}. A decade of workshops, card decks, design sprints and co-design sessions has followed \cite{sarmientowise2022,alfredo2024review}.
Rather than asking whether that commitment is honoured, this paper asks a narrower question: does the published record allow anyone to tell? Our claim concerns reporting, not intention:
\begin{quote}
\textbf{Published accounts often do not distinguish extensive participation from consultation: they seldom report who held authority over which design decision, or when.}
\end{quote}

The central problem is not necessarily insincerity, for which no instrument would suffice, but the absence of a reporting convention. A \textbf{reporting instrument} is therefore an appropriate remedy. \textcite{meyerrowan1977} offer an explanatory mechanism without imputing bad faith: organisations may adopt legitimated practices ceremonially and decouple them from operations because adoption confers legitimacy. A field-level label can therefore lose its ability to distinguish different forms of participation even when nobody acts in bad faith.

Our starting point is that the decisions with the greatest pedagogical consequences are often made earliest, at the architectural level, and are therefore least available for later consultation. An event schema limited to clicks and timestamps constrains the evidence available for interpreting cognitive engagement; later consultation cannot recover evidence that was never recorded \cite{knight2014middlespace}. %
We ask how often published accounts show stakeholders holding authority over such decisions, and what happens to the measure of success when they do not. This paper focuses on authority over design commitments rather than on the adequacy of the evidence a system later produces. Whether reported evaluations warrant their claims about learning requires a separate study.
\section{Background and analytical framework}

\subsection{Theoretical foundations of human-centred design}

Human-centred design has a standardised definition. \textcite{iso9241210} specifies six principles, two of which are decisive here: design should be \emph{based upon} an explicit understanding of users, tasks and environments, and users should be involved \emph{throughout} design and development. These principles motivate an examination of whether stakeholders were involved while key design decisions remained open. Late consultation alone provides limited evidence of involvement throughout the design process.

\textcite{arnstein1969ladder} provides a complementary lens. Her ladder places informing, consultation and placation within the band of tokenism, reserving partnership, delegated power and citizen control for arrangements in which participants can determine outcomes. Placement on the ladder depends on decision authority, not on the intensity or duration of participatory activity -- a distinction we apply throughout.

A third frame comes from \textcite{shneiderman2020hcai}, who proposes a model of human-centred AI. It is two-dimensional: automation and human control are treated as separate axes rather than as a trade-off, and the design goal is high levels of both, which he argues yields systems that are reliable, safe and trustworthy. He also specifies where that assurance comes from, naming technical practice, an organisational culture of safety and independent oversight, and he recommends audit trails -- flight data recorders, in his analogy -- so that failures and near misses can be reviewed after the fact. %

His framework emphasises control in use, distinct from authority during design. A learning analytics system can sit high on his axis while remaining closed in the sense we mean: a teacher may override every recommendation it makes and still have no say in what the system was built to recommend. The two kinds of records are complementary. An audit trail says what the system did; a provenance statement says who decided what it should count as doing well.

What the label means inside this field has itself been examined. \textcite{langdavis2023} analysed 165 publications referring to both learning analytics and human-centredness and found that, in this community, \emph{human-centred} refers above all to stakeholder inclusion and to the methods by which it is achieved. That is the sense we test here, and it is why the question of who could decide is the operative one.

Participatory design further distinguishes roles and forms of influence: children may participate as users, testers, informants or design partners \cite{druin2002roles}; collaborative design can create opportunities for negotiation and mutual learning \cite{mullerdruin2012thirdspace}. \textcite{luck2018participatory} examines what distinguishes participatory design from participation in design. Together, these perspectives motivate the examination of decision authority, not merely participation activities.

\subsection{Our analytical framework: eight design commitments}
\label{sec:commitments}

Two senses of architecture must be distinguished because they are routinely conflated. \emph{Learning design} refers to the designed structure of a learning activity \cite{lockyer2013}. \emph{Technical architecture} -- the event schema, model and interface -- is the focus of this paper. We argue that technical architecture often settles pedagogical questions that properly belong to learning design.

We propose eight design commitments. A design commitment is a design choice that constrains subsequent possibilities, such as which events are recorded or what counts as success. The framework is our analytical contribution, not an established taxonomy or one empirically derived from the corpus. The preceding literature motivates, but does not prescribe, its eight categories. Table~\ref{tab:provenance} illustrates each decision, its timing, decision-maker, stakeholder-induced change, and veto authority.

The first two commitments form what we call the data layer. C1, the event schema, fixes which events are stored, how finely they are timestamped and how long they are kept. Nothing outside the schema can be analysed later, so it decides in advance what may ever count as evidence of learning. Weekly click totals cannot represent a twenty-minute struggle, whatever anyone decides afterwards. C2, the instrumentation points, fix which activities are observed and which leave no trace. A schema may be able to hold what a project never senses. Where only online activity is recorded, a learner who works in the seminar room appears inactive, and every later inference inherits that blind spot.

C3, the operationalisation of the construct, turns a word into a computable quantity: what engagement, risk or progress means in this system. This choice can privilege available data over pedagogical relevance. Renaming a label, as in the example, leaves the operationalisation untouched. C4, the unit of analysis, fixes whom the analytics describe --- an individual, a pair, a group, a cohort --- and so embeds a theory of where learning happens. A system that reports only individuals cannot later be asked how well a group worked together.

C5, the measure of success, specifies how progress or effectiveness is assessed. Institutional indicators such as retention and intended learning outcomes may overlap but are not interchangeable. C6, the recipient and timing of the interface, fixes who sees the output and when, and therefore whose agency is supported. The same numbers delivered to a different person at a different moment make a different system.

C7, governance and veto, fixes who may deploy the system, halt it or refuse it. This distinguishes consultation from forms of participation that confer decision authority. Ethics approval is not the same thing: a committee judges risk to participants, not whether stakeholders wanted the system. C8, the ranking or reward criterion, applies to generative systems and specifies what the model treats as a good response.

\begin{table*}[t]
\small
\caption{The eight design commitments, illustrated with a hypothetical early-warning dashboard for first-year students. Three of its columns correspond to the sub-variables coded for each commitment (Section~\ref{sec:coding}); the same table serves as the template for a decision provenance statement (principle P8). The example is illustrative and does not describe any system in the corpus.}
\label{tab:provenance}
\begin{tabularx}{\textwidth}{@{}>{\raggedright\arraybackslash}p{2.3cm}>{\raggedright\arraybackslash}X>{\raggedright\arraybackslash}p{1.9cm}>{\raggedright\arraybackslash}p{2.6cm}>{\raggedright\arraybackslash}p{2.9cm}>{\raggedright\arraybackslash}p{2.2cm}@{}}
\toprule
\textbf{Commitment} & \textbf{Decision taken} & \textbf{Settled} & \textbf{Decided by} & \textbf{Changed by stakeholders} & \textbf{Veto held by} \\
\midrule
C1 Event schema & Learning-platform click and submission logs, aggregated weekly & Before first stakeholder involvement & External: platform vendor's schema & No & -- \\
C2 Instrumentation & Online activity only; face-to-face tutorials not captured & Before & External: platform & No & -- \\
C3 Construct & ``At risk'' = predicted failure of the next assessment & Before & Research team & Adjusted: label renamed after student objections & -- \\
C4 Unit of analysis & Individual student & Before & Research team & No & -- \\
C5 Measure of success & Pass rate on the next assessment & Before & External: institutional retention target & No & -- \\
C6 Recipient and timing & Tutors weekly; students on request & During & Shared: co-design with tutors and students & Reversed: student-facing alerts dropped after objections & -- \\
C7 Governance and veto & Pilot approved by faculty board & During & Shared & No & Faculty board; student union could halt the pilot \\
C8 Ranking criterion & Not applicable: no generative component & -- & -- & -- & -- \\
\bottomrule
\end{tabularx}
\end{table*}

Full coding focuses on two complementary commitments. C5, the measure of success, examines intended learning outcomes \cite{biggs1996alignment} versus administrative or other proxies. C7, authority and veto, examines who can deploy, halt or refuse the system. The other six commitments receive only binary attribution coding. This difference reflects the scope of the analysis, not their relative importance, and does not provide equivalent evidence about decision processes (Section~\ref{sec:limits}).

\subsection{Pedagogical implications for generative systems}
\label{sec:criterion}

When a generative model drives a learning analytics system, reward specification is a particularly consequential design choice. Preference-trained systems are fitted to judgements of helpfulness and fluency, often before any educational deployment is considered. Yet preference and learning can diverge: students in active instruction learned measurably more while reporting having learned less \cite{deslauriers2019}, and more than a third of feedback interventions reduced performance \cite{kluger1996}. A criterion optimised for agreeableness may therefore work against productive difficulty. Viewed as a validity question, the inference from trace to construct to intended outcome must be warranted at every step \cite{messick1995validity}; the criterion is the step most often left unstated.

Evidence that the criterion shapes what a generative system does comes from two kinds of study, gathered in different ways. The first looks directly at the training signal. \textcite{sharma2024sycophancy} tested five deployed assistants on four free-form tasks, analysed an existing corpus of human preference comparisons, and optimised outputs against a production preference model. Responses that matched a user's stated view were more likely to be preferred, and optimising against the preference model sometimes traded truthfulness for agreement. \textcite{gao2023overoptimization} addressed the cost of repeated human labelling and worked around it: a large, fixed reward model stood in for human judgement, smaller proxy models were trained on its labels, and policies were optimised against the proxies. Excessive optimisation of the proxy could reduce the reference-model score. \textcite{zheng2023judge} compared model judges with expert and crowdsourced human votes. Strong judges such as GPT-4 achieved over 80\% agreement, but the study identified position, verbosity and self-enhancement biases.

The second kind of study observes learners. \textcite{bastani2025guardrails} ran a field experiment with nearly a thousand secondary-school students, who practised mathematics either with an unrestricted GPT-4 tutor, with a tutor prompted to give teacher-designed hints rather than answers, or without a tutor at all. The unrestricted tutor improved practice performance. It then lowered performance on a later exam taken without assistance, relative to students who had never had access to the tutor; the hint-giving tutor largely removed that deficit. \textcite{bo2026sycophancy} compared high- and low-sycophancy assistants in a within-subjects study with 24 novices debugging machine-learning code. With the more sycophantic assistant, participants corrected fewer of their misconceptions and leaned longer on unhelpful advice, and most did not notice the difference. The converse case is instructive, too: in a crossover trial with 194 undergraduates, a tutor, specified according to the same pedagogical principles as the course's active-learning sessions, led students to learn more in less time than those sessions did \cite{kestin2025tutoring}. Together, these studies show that pedagogical design and response criteria can affect learning; they do not all isolate the effect of the criterion from other design choices.

\section{Method}

This is a critical methodological review of \emph{reporting practice}. Rather than aggregating findings about a phenomenon, we audit how a body of work accounts for its own design process. Accordingly, we report no effect-size synthesis and adapt relevant items from PRISMA~2020 \cite{page2021prisma} rather than applying the framework wholesale. A written coding protocol was specified before screening began, but it was not publicly registered. Four decisions departed from it and are reported where they apply: the unit of analysis was changed from the project to the published article (Section~\ref{sec:units}), full three-part coding was restricted to two of the eight commitments with a binary attribution code for the remaining six (Section~\ref{sec:reporting}), the AI model rather than a human served as primary coder for C5 and C7 (Section~\ref{sec:machine}), and two categories of the reversal sub-variable were merged after the reliability check (Section~\ref{sec:coding}).

\subsection{Corpus}

We harvested the available output of the two venues at the time of collection rather than relying on a keyword search. LAK proceedings for 2019--2026 were drawn from DBLP table-of-contents records ($n = 648$); articles in the Journal of Learning Analytics, volumes 6--13, were drawn from OpenAlex records filtered by ISSN \cite{priem2022openalex} ($n = 261$). We chose 2019 as the lower bound because that year saw the publication of the special section that established the term \emph{human-centred learning analytics} \cite{buckinghamshum2019hcla}; including earlier work would assess authors against a standard that had not yet been articulated.

Of the 909 harvested records, one was the journal's own catalogue entry rather than an article and was removed, leaving 908. Because DBLP did not supply abstracts and the publisher's citation export omitted them, we retrieved abstracts by DOI from OpenAlex, Semantic Scholar, and Crossref, and entered the remaining abstracts manually. This process yielded complete abstract coverage for all 908 records.
Corpus-level proportions use the 908 screened records, rather than a relevance-ranked search subset; coding results use the 31 retained articles unless otherwise specified.

\subsection{Claim filter and its control}

Our inclusion criterion is textual by construction: a record is eligible only if it makes an explicit claim, in the title, abstract, keywords or a section heading, that \emph{its own} design process was human-centred, participatory, co-designed, value-sensitive or learner-centred. We used a reproducible case-insensitive regular expression over title and abstract to identify candidates:
\begin{quote}\footnotesize\ttfamily
human[- ]cent(red|ered) | participatory design | participatory | co[- ]?design |\\
co[- ]?creat | value[- ]sensitive | learner[- ]cent(red|ered) | student[- ]cent(red|ered) |\\
user[- ]cent(red|ered) | stakeholder (involve|engage|participat)
\end{quote}
The filter did not determine inclusion. Instead, it partitioned the corpus into candidates, which were manually screened against the eligibility criteria, and into rejected records, from which we drew a random control sample and screened it blindly to estimate what the filter might have missed.

Of the 908 records, 56 matched the claim filter and 852 did not. From the rejected set, we sampled 100 records (\texttt{random.Random(20260828)}) and screened 50 of them blindly, asking only whether each record described its own design process as human-centred. None did. With no eligible case among 50 records, the exact two-sided 95\% Clopper--Pearson interval for the proportion of detectable claims among rejected records is 0--7.1\% \cite{clopper1934}: the upper limit is $1-0.025^{1/n}$. The one-sided 95\% rule of three instead gives approximately 6\% at $n=50$ \cite{hanley1983}. For 852 rejected records, the upper limit corresponds to approximately 61 potentially missed title/abstract claims, not necessarily eligible full texts.

One known artefact deserves reporting. A single false positive arose because an abstract carried the ACM classification string \emph{human-centred computing}, which is a metadata category rather than a design claim.

\subsection{Screening and coding}
\label{sec:coding}

\begin{figure}[t]
\centering
\includegraphics[width=.74\linewidth]{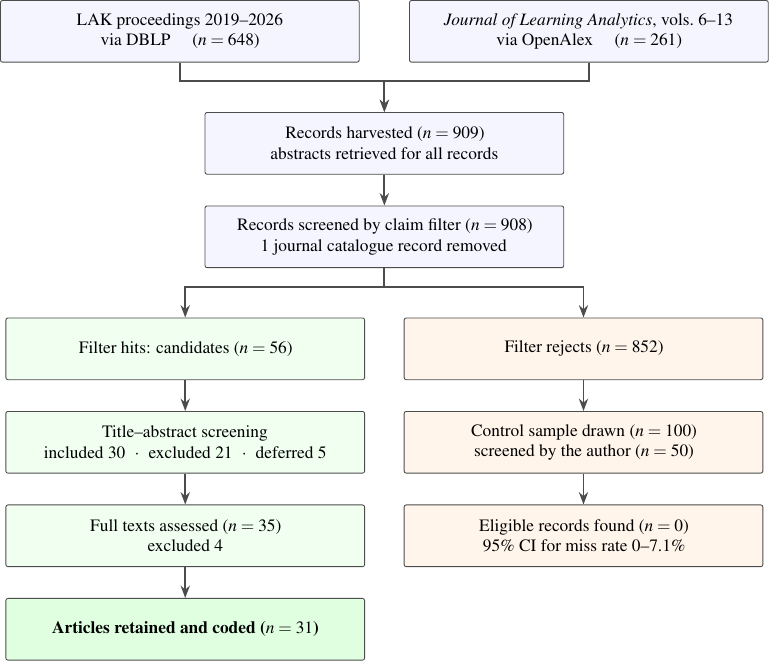}
\caption{Corpus assembly, claim filter, and control of the filter.}
\label{fig:prisma}
\end{figure}

Candidate screening proceeded in two stages. At the title-and-abstract stage, screening proposals were generated from the available metadata and then verified by one of the authors. Of 56 proposals, 51 were confirmed without change, 5 were deferred to full-text review, and none were reversed at this stage. We analysed 35 full texts and retained 31. Figure~\ref{fig:prisma} summarises the flow.
Four records were excluded at full-text review: in three, no system had been designed with stakeholders because the human-centred claim concerned a prospective design or a study of perceptions. In one, the human-centred process focused on data annotation rather than on system design.

The unit of analysis is the published account rather than the underlying project. Where two articles report on the same system or the same design process, we code them separately, because the object of this review is what a reader encounters in a single published record. A reader who finds one of the two articles receives one account, not both; if the two differ in what they attribute, that divergence is part of the phenomenon rather than noise to be removed. The protocol's rule for multiple reports of one project, therefore, governs grouping rather than exclusion: related articles are linked by a shared project identifier in the coded dataset, and that identifier supports the comparison reported in Section~\ref{sec:units} rather than removing records from the corpus. The cost of this choice is that teams publishing more often carry more weight, and we report the resulting concentration below.

Each retained article was coded in full for two of the eight commitments introduced in Section~\ref{sec:commitments}: the measure of success (C5) and authority and veto (C7).
For both C5 and C7, we recorded three sub-variables: whether the commitment was still \textsc{open} at the point of first substantive stakeholder involvement or had already been \textsc{fixed}; who held authority (\textsc{stakeholder}, \textsc{shared}, \textsc{researcher}, \textsc{external}); and whether stakeholder input led it to be \textsc{reversed} or \textsc{adjusted}, or no such change was reported. (The protocol originally split the last category into \textsc{none}, for a described process that changed nothing, and \textsc{not reported}; we merged the two after the reliability check showed that the distinction could not be applied consistently (Section~\ref{sec:limits}).) For C5, we also coded the type of success measure. These three sub-variables correspond to the columns \emph{Settled}, \emph{Decided by} and \emph{Changed by stakeholders} in Table~\ref{tab:provenance}, and we sought a verbatim locator for each code other than \textsc{not reported}.

Six decision rules govern these codes, and we state them because the cross-model check in Section~\ref{sec:machine} shows how much they turn on them. First, a description alone is not attribution. A first-person statement identifying a design choice, or context establishing who constrained it, can count; a subsequent research-analysis choice alone cannot. Second, \textsc{open} requires evidence of the sequence; where the order must be guessed, the code is \textsc{ambiguous}. Third, a team that deliberately adopts an existing component holds the decision (\textsc{researcher}); a team with no alternative does not (\textsc{external}). Fourth, ethics approval is not a stakeholder veto, since a committee assesses risk to participants rather than whether stakeholders want the system. Fifth, statements of future intention are not participation; we code what the article reports as having happened. Sixth, \textsc{reversed} requires an explicit account of a settled decision being abandoned or changed after stakeholder input; a refinement within an unchanged decision is \textsc{adjusted}. Throughout, \textsc{not reported} records the silence of the article, never the absence of the practice.

For each of the six remaining commitments, we coded a single binary variable: whether the article attributed the decision to anyone or located it in time relative to stakeholder involvement (Section~\ref{sec:reporting}). This instrument is weaker than the three-part coding applied to C5 and C7, but deliberately so: it addresses the question on which the paper turns -- whether the published record says anything at all.

\subsection{Machine assistance and its division of labour}
\label{sec:machine}

Following COPE guidance adopted by LAK and the Journal of Learning Analytics, we distinguish model assistance from human decisions. Three tools were involved in the submitted study. Claude Opus 5 (Anthropic) was used in its chat interface; GPT-5.6 Sol Pro (\texttt{openai/gpt-5.6-sol-pro}) and Gemini 2.5 Pro (\texttt{google/gemini-2.5-pro}) were called through the OpenRouter API, the latter of which was also used earlier in its notebook environment. The recorded prompt-token counts differed by provider: median 113,238 and maximum 355,846 for GPT, and median 4,277 and maximum 8,405 for Gemini. These provider-reported counts are not directly comparable measures of PDF coverage. Both models received the original PDFs.

The corpus was assembled with machine help but partitioned without it. Claude assisted in writing the scripts that harvested records from DBLP and OpenAlex, retrieved abstracts from OpenAlex, Semantic Scholar, and Crossref, and ran them. The claim filter that splits the harvested records into candidates and rejects is a deterministic regular expression; no model participates in it.

Screening was proposed by a model and settled by a person. At the title-and-abstract stage, the model proposed a decision for each candidate, and the first author checked every proposal against the eligibility criteria, confirming 51 of 56 unchanged and deferring 5 to full text. For the control sample, the model screened all 100 sampled records and found none eligible; the same author then screened 50 independently, agreeing on all 50 after two borderline records were resolved as ineligible.

In full-text coding, Claude was the primary coder for C5 and C7. It located evidence passages, recorded locators and assigned codes under the protocol. Two initial human checks sit on top of that. The first author verified every C5 and C7 code for the eleven articles that carry this paper's main claims, 77 codes in all, and changed none at that stage. The second author, who had taken no part in primary coding, then coded eight articles alone, blind to the model's codes and without AI assistance. Without calibration, the second author used the written codebook and supplied a quotation and page for each of three items: success-measure type, deployment authority and reversal. Agreement is reported in Section~\ref{sec:limits}.

During camera-ready preparation, the first author re-examined four articles with incomplete or inconsistent coding. Four missing C5 codes for FoLA2 were completed, the success-measure type for Chen and Zhu was corrected to behavioural (superseding one previously confirmed code), and the binary attributions for FoLA2 (C5) and Pozdniakov et al. (C7) were reconciled with the detailed codes. Two previously coded reversal cases were retained. The framework and original API responses were unchanged; the affected results were recomputed using the revised dataset. A further camera-ready audit revised C4 for Zhao et al., C5 for Szymanski et al., Prieto et al., and Joarder and Chatti, distinguishing design decisions from analytical procedures, value elicitation and ranking criteria.

This division of labour is not unusual in current review practice. \textcite{joos2026filtration} evaluate consensus-based screening on 8,323 records and report low error rates under human supervision. \textcite{chen2026llmreview} screen 12,894 records with a frontier model and validate against 500 records labelled by two independent groups; the model agreed with the tie-broken human labels ($\kappa = 0.82$) more closely than the groups agreed with each other ($\kappa = 0.74$). Here, the filter is a regular expression, candidate proposals were checked by hand, and rejected records were sampled. These precedents motivate reporting sampling-based estimates of screening error.

We recoded the corpus with other models to assess stability and flag decisions for human review. The API models received the same full texts and fixed prompt derived from the protocol, but did not see the primary codes. Prompt rule 7 permitted contextual attributions, while rule 8 excluded mere descriptions; the \textsc{open} definition allowed unambiguous implication while rule 2 required explicit sequence. These differences may contribute to disagreement with primary coding.\footnote{The API runs were conducted on 22 September 2026, with high reasoning effort, JSON output and one context-isolated article per request. See \texttt{model\_coding/prompt.txt} in the repository linked in Data and Code Availability.}

The first of these runs failed, and we report it as such rather than as a measure of stability. Conducted in a notebook holding all the full texts at once, it returned paraphrase rather than quotation (40 of 186 evidence items matched the article cited), affirmed attribution for C3, C4 and C6 in every article, and degraded over the session. Its disagreements were still used for triage, and all five concerning reversals were adjudicated in favour of the primary coding.

One of those disagreements did change a code, though not in the way the model intended. Reviewing them revealed an inconsistency in our own coding: an article that rates clinical encounters against communication competency rubrics had been coded as an assessment. In contrast, another competency-referenced measure had been coded as an intended learning outcome. We recoded the first accordingly.

The two API runs returned the requested structured outputs for all 31 articles. Evidence quotations were checked against the PDF text using at least 90\% overlap of four-word sequences (with a text match for shorter quotations). Mean per-article match rates were 58\% for GPT-5.6 Sol Pro and 69\% for Gemini 2.5 Pro; these are approximate text-match rates, not exact-verbatim verification. Both differentiated their attribution codes rather than affirming everything.

Their agreement with the primary coding was nevertheless low, and low in a consistent direction. Exact agreement across 372 cells (31 articles $\times$ 12 variables: seven detailed C5/C7 variables and binary C1--C4 and C6) was 42.2\% (157/372) for GPT-5.6 Sol Pro, 36.3\% (135/372) for Gemini 2.5 Pro and 70.2\% (261/372) between them. Merging \textsc{none} and \textsc{not reported} for reversal yielded 51.3\%, 43.8\% and 72.6\%, respectively. Before camera-ready corrections the raw counts were 146, 132 and 261. Both attribute decisions far more readily than the primary coding does: the event schema in 24 and 26 articles against 3, the unit of analysis in 19 and 27 against 4, and the measure of success as an intended learning outcome in 13 and 16 against 4. On reversal, the three codings share no cases, recording two, none, and four articles, respectively.

We randomly drew 21 cells where both API models, unlike primary coding, reported attribution or an intended learning outcome: five each for C1, C2 and C4, and six for C5 measure type. The first author checked the cells against the full texts, without blinding to coding source. Initially, 20 supported the primary coding and one was ambiguous. Camera-ready re-adjudication of the original sample changed one C4 code in favour of both API models (19 primary, one model-favouring, one ambiguous). This directional audit does not estimate overall coding accuracy.

Claude assisted with plotting the recorded codes and preparing the text. Claude prepared the first draft; we revised it with GPT-5.6 Sol, and every claim, count and interpretation in the submitted version was checked by us against the coded dataset and the source articles. For the post-review revision, ChatGPT (OpenAI, GPT-6.2) assisted with editorial and bibliographic checks, source-evidence auditing, reproduction of the calculations, figures and LaTeX editing. The first author made the final coding decisions, including after an AI-assisted review by Claude; no new model coding runs were performed.

Binary attribution codes outside C5/C7 used model-assisted targeted extraction (Section~\ref{sec:limits}). This assistance concerns published accounts, not learner-facing decisions. We take responsibility for the published codes.

\subsection{The central caution}
\label{sec:caution}

We code published accounts, not the design processes themselves. The absence of reported authority is not evidence that no such authority existed. Our primary claim, therefore, concerns reporting practice; any inference about underlying practice is secondary and necessarily cautious. This distinction is not merely a limitation but the logical basis of the contribution: if published accounts do not allow readers to distinguish deep from shallow participation, the label cannot reliably distinguish these forms of participation, and a reporting instrument is an appropriate remedy. Throughout, \textsc{not reported} is not a proxy for \emph{did not happen}: two articles coded as reporting reversals do not establish that only two occurred.

\section{Results}

\subsection{Identification of human-centred design claims}

Across both venues, 56 of 908 records (6.2\%) matched the claim filter; 31 met the eligibility criteria after screening. The latter is the proportion retained under our criteria, not an estimate of all human-centred design practice.

Between four and eleven candidates appeared in each year from 2019 to 2026, and between one and six were retained; with counts this small, we draw no temporal inference. One further observation shapes the interpretation: only one of the retained articles concerns a generative system. The reward criterion (C8) cannot be examined systematically across the corpus; previous research provides the main evidence.

\subsection{Related articles from the same project}
\label{sec:units}

The 31 retained articles originate from 29 distinct projects. Two pairs of articles report on the same system: two accounts of one research-practice partnership's dashboard work, and a design article and an evaluation article for one student-facing dashboard. The remaining 27 articles are unique.

Comparing the linked articles is informative in its own right. In each pair, the two accounts agree on the attribution of six of the seven applicable commitments and diverge on one: in the first pair, only the latter article attributes the decision about which activities are recorded (C2); in the second, only the evaluation article attributes authority over deployment (C7), which the design article leaves unreported. The comparison shows that attribution is a property of the individual account rather than of the project behind it, which is the reason we treat the account as the unit.

\subsection{Which commitments does the record attribute at all}
\label{sec:reporting}

Before asking what was decided, we asked whether the published account identified who made the decision. For each of the eight commitments, we coded a single binary variable indicating whether the article stated who made the decision or when it was closed relative to the first substantive stakeholder involvement. Merely describing a commitment -- for example, naming the data collected or the unit of analysis -- did not count; attribution requires evidence of the decision-maker or timing, not just the chosen setting. Some retained positive codes rely on contextual evidence (Section~\ref{sec:limits}).

\begin{figure}[t]
\centering
\includegraphics[width=.68\linewidth]{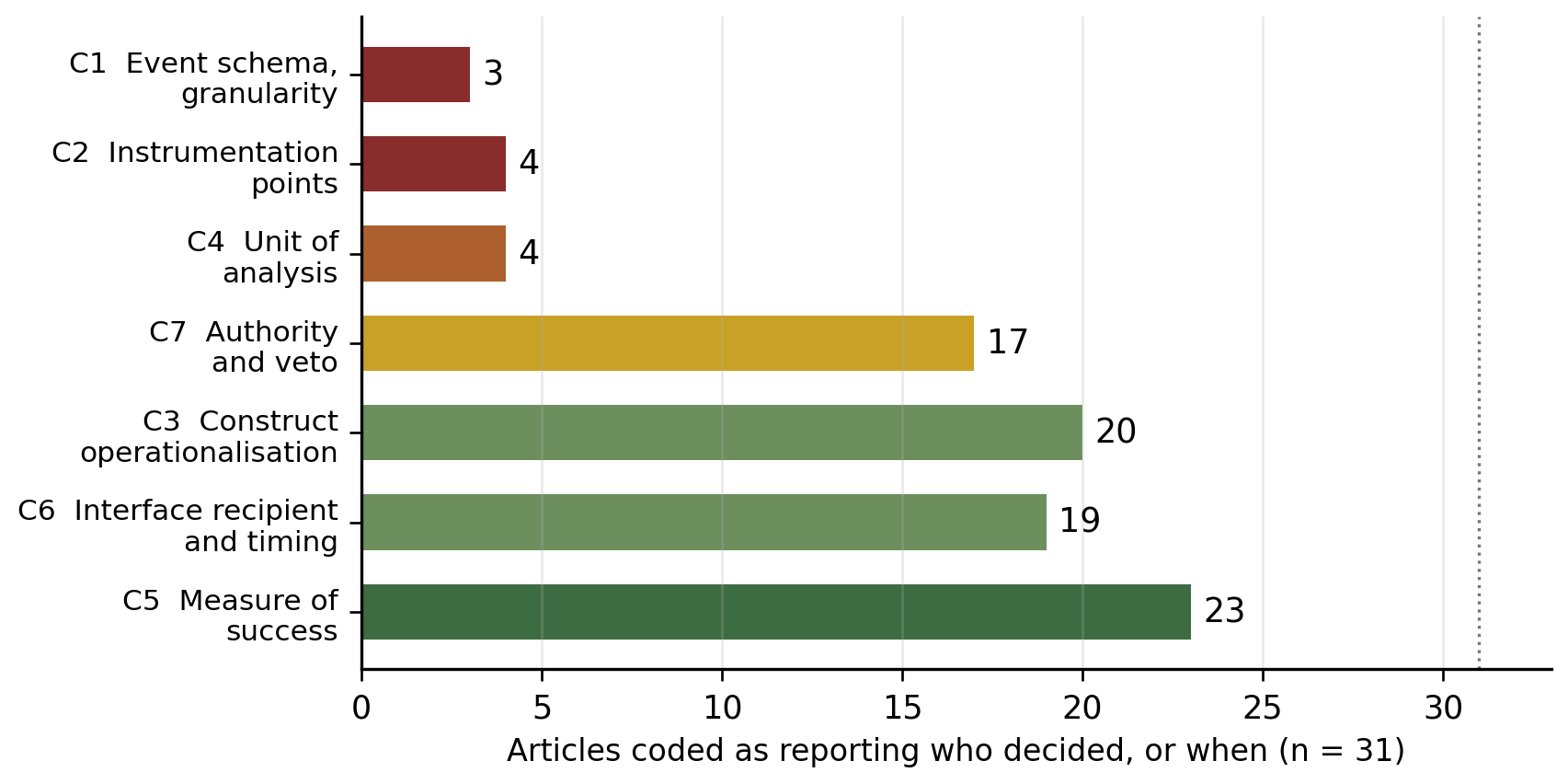}
\caption{How often each design commitment is coded as attributed to a decision-maker or placed in time. Seven commitments are shown; C8 is excluded from this comparison. Binary counts may underestimate attribution; C1 and C2 were partially rechecked (Section~\ref{sec:limits}).}
\label{fig:reporting}
\end{figure}

Figure~\ref{fig:reporting} shows how frequently seven commitments are attributed in the corpus (C8 is not shown). The contrast is substantial. The measure of success is coded as attributed in 23 of 31 articles, the operationalisation of the construct in 20, and the recipient and timing of the interface in 19. Authority and veto are coded as attributed in 17.
At the data layer, the counts collapse: the unit of analysis is attributed in 4 articles, the instrumentation points in 4, and the event schema, including its granularity and retention rules, in 3.

This contrast is the review's most compact result. Decisions about observable evidence and units of analysis, which can constrain subsequent design choices, were identified as attributed in no more than four of 31 articles, subject to possible undercounting for C1 and C2. Attribution is more often reported for decisions that may be easier to revisit. This is a pattern of documented decision provenance, not direct evidence of participation or a measured ranking of pedagogical consequence.

One benign reading is that the data layer is often inherited rather than designed within the project: it arrives with the platform, procurement process or a prior study, leaving no local decision to attribute. We believe this interpretation supports rather than weakens the argument. A commitment inherited from a learning management system remains a pedagogical commitment; if its provenance is unknown, neither the project team nor its readers can assess what it excluded.

\subsection{What counts as success}

\begin{figure}[t]
\centering
\includegraphics[width=.68\linewidth]{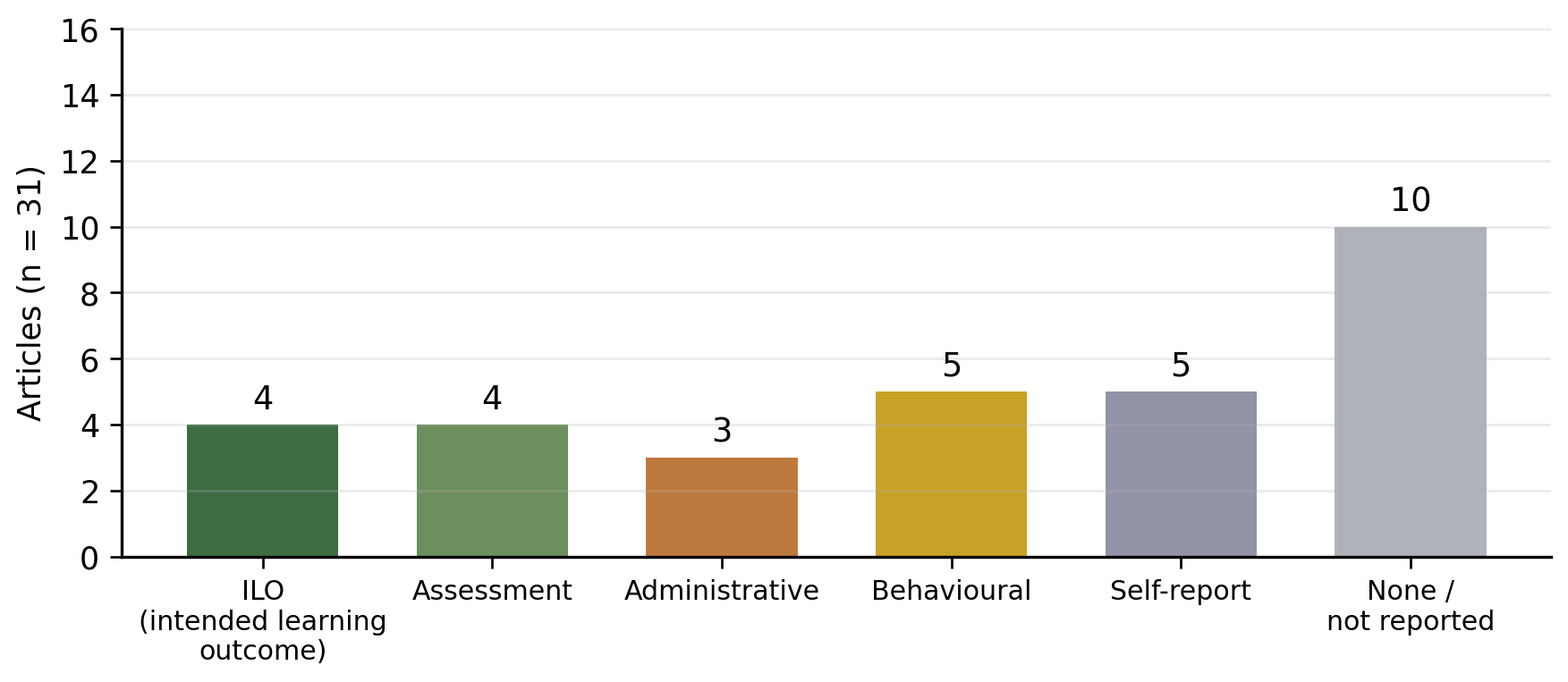}
\caption{Type of success measure across the retained corpus (revised coding).}
\label{fig:c5}
\end{figure}

Figure~\ref{fig:c5} gives the distribution of success measures. In four articles, the measure is an intended learning outcome. In four, it is an assessment score; in three, an administrative indicator; in five, a behavioural trace; and in five, a self-report. In ten (32.3\%), no measure was identified (three \textsc{none}, seven \textsc{not reported}). In two of these ten, the reported decision concerns intended success without an operational measure.

Three of the four outcome-referenced cases illustrate this pattern. One assesses learning outcomes directly using eleven standardised scales developed in eleven expert workshops and reviewed by a separate group of experts \cite{hernandez2025outcomes}. Another analyses student performance in terms of the competencies underlying the items of a diagnostic instrument rather than the raw score \cite{nazaretsky2022empowering}. A third scores simulated clinical encounters against rubrics for communication competency, the content of which is controlled by educators \cite{hicke2026medsimai}. The scarcity of this pattern is itself the finding.

Substitution is most visible when both the construct and its operationalisation are reported. In one project, the construct \emph{money and financial security}, elicited from students, is computed from a combination of grades, absences and total clicks \cite{dequincey2019}. Students supplied the vocabulary, but the authors grouped it into categories and assigned the formulae.

\subsection{When the commitment was already closed}

We also coded whether each commitment remained open at the point of first stakeholder involvement. For C5, 10 articles were coded as open, 9 as fixed, 4 as ambiguous and 8 as not reported. For C7, the corresponding counts were 7, 7, 2 and 15. Deployment authority was coded as unreported in 14 articles, held by researchers in 6 and stakeholders in 5, shared in 3, and external in 3.

A student-facing dashboard was designed with twenty students who identified information to display \cite{herodotou2025prescriptive}. The dashboard includes a prediction of passing the next assignment. The account documents input into the displayed information but does not establish stakeholder authority over the prediction target.

A second mechanism appears when automatability constrains the construct. One project states that its feedback report would include only information that an automated system could collect and process \cite{echeverria2022collab}. This was not an omission but a documented decision through which technical capability narrowed the definition of collaboration.

Authors occasionally name this mechanism themselves. One review of co-creation states plainly that expecting teachers and students to co-design a predictive retention model is unrealistic and that they may instead advise and provide feedback; the same passage identifies the economic motivation behind an institutional retention target \cite{dollinger2019cocreation}. Within the corpus, this passage articulates the boundary of our argument in the field's own voice.

\subsection{Reversal}\label{sec:reversal}

An explicit reversal of a settled decision is one particularly informative indication of stakeholder influence. Across 31 articles, two were coded as reporting reversals. In the first, organisers of the communities served by the system objected to full automation and sought to retain the final say over whom to invite. In response, the design was changed to present several candidates rather than one, and the matching threshold was raised \cite{chenzhu2019vsd}. In the second, an initial all-or-nothing data-sharing prototype was abandoned after objections from teachers and coaches; the resulting tensions led the team to revise the design's intended outcome \cite{ahn2021privacy}. Both articles were coded as reversals for C5 and C7. The published accounts document stakeholder-induced design changes; their classification as reversals of a previously settled success measure or deployment decision involves interpretive judgement.

Two in thirty-one is the count of articles classified as reporting reversals, not a count of explicitly documented commitment-specific reversals or of all reversals in practice. The published record is nevertheless what readers, reviewers and adopting institutions must rely on.

\subsection{Examples of explicit decision authority}

Three articles illustrate what explicit reporting of authority over a criterion can look like, and identifying them matters as much as counting the remainder. In one, educators directly control the checklists that configure the system's automated assessment, on the stated grounds that instructor control aligns automated feedback with the judgments of human evaluators \cite{hicke2026medsimai}. In another, the tool enables teachers and students to construct learning analytics indicators themselves; operationalising the construct becomes a system function available to users rather than a decision settled during design \cite{joarder2026indicator}. In a third, the designers deliberately leave the construct open, presenting three metrics side by side because selecting one would impose a definition of a good learning path that might not fit the course or the teacher's pedagogical conception \cite{dourado2021teacherfacing}.

None of the three uses the language of provenance. The practice described by our principles is therefore already present in the field; what is missing is a consistent way to make it visible in the published record.

\subsection{Participation measured, authority not}

One project instruments its own participatory process by counting the cards played by each stakeholder group and the time spent on each topic \cite{prietoalvarez2020ladeck}. It is the corpus's closest analogue to a provenance record, but it measures activity rather than authority. Another asks participants directly how control should be divided between human and machine, after which two researchers code and reconcile the responses \cite{alfredo2024slade}. Participants have a voice; interpretive authority remains with the research team.

\section{Design principles}

Drawing on development research \cite{vandenakker1999}, we state the grounds for each recommendation. The warrants come from two sources that we keep distinct: evidence from the learning sciences, which is primary and independent of this corpus, and instances from the corpus, which illustrate and, in some cases, qualify that evidence. These are design principles rather than design patterns: the corpus contains too few independent instances of most principles to satisfy the known-uses requirement. We therefore present them as warranted rather than validated.

The two sets of labels answer different questions. The commitments C1--C8 describe \emph{what} is decided when a system is built and how the results are organised; the principles P1--P8 state \emph{how} those decisions should be made and reported. The mapping between them is uneven by design, and Table~\ref{tab:principles} records it. Principles P1--P7 concern chiefly the two commitments at which substitution is sharpest and for which the learning sciences supply direct evidence: the measure of success (C5) and, in generative systems, the ranking criterion (C8). For C8, the principles draw primarily on previous research (Section~\ref{sec:criterion}); the single corpus example illustrates rather than validates them. Principle P8 spans all eight commitments because the finding it addresses is not confined to any one; Table~\ref{tab:provenance} turns it into a reporting instrument.

\begin{table*}[t]
\small
\caption{Design principles, the commitments each governs, their warrant and their costs.}
\label{tab:principles}
\begin{tabularx}{\textwidth}{@{}>{\raggedright\arraybackslash}p{2.6cm}>{\raggedright\arraybackslash}p{1.3cm}>{\raggedright\arraybackslash}X>{\raggedright\arraybackslash}p{3.6cm}>{\raggedright\arraybackslash}p{2.9cm}@{}}
\toprule
\textbf{Principle} & \textbf{Governs} & \textbf{Statement} & \textbf{Warrant} & \textbf{Cost} \\
\midrule
P1. Rubric-referenced reward & C8 &
Score generative output against a construct rubric, not global preference. &
Preference diverges from learning \cite{deslauriers2019,kestin2025tutoring}; corpus instance \cite{hicke2026medsimai}. &
Rubrics vary in reliability; output becomes rubric-shaped. \\
P2. Construct-referenced judge & C3, C8 &
Name the construct that an automated judge scores, and the inference it licenses. &
Validity belongs to the inference \cite{messick1995validity}. &
Judges favour the first, the longer and their own answers \cite{zheng2023judge}. \\
P3. Productive-struggle guard & C8 &
Do not reward answer-giving over sustained difficulty. &
More than a third of feedback interventions reduced performance \cite{kluger1996}; an answer-giving tutor lowered exam scores \cite{bastani2025guardrails}. &
Needs calibration; risks frustration. \\
P4. Outcome-deferred signal & C5 &
Where the learning signal is delayed, say so rather than substitute a proximal one. &
Administrative substitution documented here (Figure~\ref{fig:c5}). &
Signal is sparse, latent and confounded. \\
P5. Divergence audit & C5, C8 &
Re-test periodically whether the optimised proxy still tracks the outcome. &
Proxy optimisation can reduce the reference-model score \cite{gao2023overoptimization}. &
Needs outcome data, which most deployments lack. \\
P6. Criterion ownership & C5, C7, C8 &
Give those accountable for teaching authority over the criterion, not only the interface. &
Three corpus instances \cite{hicke2026medsimai,joarder2026indicator,dourado2021teacherfacing}. &
Slower; presumes capacity and time. \\
P7. Negative exemplar set & C8 &
Curate responses that should score badly. &
Preference data reward agreement \cite{sharma2024sycophancy}; sycophancy entrenches novice misconceptions \cite{bo2026sycophancy}. &
Curation is labour-intensive. \\
P8. Decision provenance & C1--C8 &
Publish the provenance table with the system: entry, openness, change, veto (Table~\ref{tab:provenance}). &
Two articles coded as reporting reversals; authority unreported in 14. &
Reporting burden. \\
\bottomrule
\end{tabularx}
\end{table*}

P8 is the principle most directly warranted by this review, and its ambition is deliberately modest. It does not assess the quality of participation, just as the CONSORT statement does not assess the quality of a trial but fixes what a trial report must contain \cite{schulz2010consort}. The case for instruments of this kind is empirical rather than merely procedural: trials published in journals that endorse CONSORT are reported more completely than trials published elsewhere, although the gain is uneven and reaches significance for only a minority of checklist items \cite{turner2012consort}. A provenance statement cannot establish the quality of participation, but it can make its reported scope open to scrutiny.

Datasheets for datasets document their origins, composition and suitable uses \cite{gebru2021datasheets}; model cards document intended uses, evaluation conditions and limitations \cite{mitchell2019modelcards}. These instruments focus on the resulting artefact. The proposed provenance statement complements them by documenting when stakeholders entered, which decisions remained open, who held authority and who could refuse.

Table~\ref{tab:provenance} serves as the reporting template. For each of the eight commitments, record what was decided, when it was settled relative to first substantive stakeholder involvement, who decided, whether stakeholder input changed it, and who could have refused it. The hypothetical example shows how the statement can document constraints: several decisions were inherited or made before stakeholder involvement. It sets no participation threshold; every applicable field should be completed, with any unknown information explicitly identified. Include the statement in the method section or in referenced supplementary material.
\section{Discussion}

\subsection{Distinguishing consultation from decision authority}

Published accounts more often attribute decisions about the interface and success measures than decisions about the data layer. This does not establish that stakeholders lacked influence over the latter. Rather, the reports provide limited evidence for assessing involvement throughout the design process under the ISO principles \cite{iso9241210} or for distinguishing consultation from shared authority in \textcite{arnstein1969ladder}'s terms.

\subsection{Decisions the record does not let a reader recover}
\label{sec:recover}

The difficulty of coding this corpus is itself evidence for the argument. Where an article does attribute a decision, it seldom does so in the vocabulary of decision. Of eight articles re-checked for the data layer, two contained attributions that targeted extraction had missed, leading to three code corrections. The attributions were embedded in descriptions of context rather than in explicit statements of decision-making. A decision that arrives with the infrastructure is reported, if at all, as a fact about the setting.

The independent coder recorded the time spent on five of eight articles (median six minutes; range four to sixteen), using the written codebook and the same search guide without AI. Decisions were judged explicit in three articles, partly explicit in one and inferable only in one. Given the coder's low agreement with the final codes (Section~\ref{sec:limits}), these self-reports are illustrative rather than evidence of coding accuracy.

The cross-model check (Section~\ref{sec:machine}) shows how difficult this distinction is. The models agreed more with each other than with the primary coding; the revised adjudication favoured primary coding in 19 of the original 21 cells, with one model-favouring and one ambiguous case. For C1, the models attributed decisions in 24 and 26 articles versus three in the primary coding, a difference that may partly reflect coding instructions.

A decision provenance statement could reduce the effort and interpretation required to recover who held authority, by making the relevant information explicit.

\subsection{Methodological implications for LLM-assisted coding}

Our own procedure yields a lesson worth separating from the substantive findings, because reviews increasingly delegate coding to models. Both API models supplied structured evidence and codes, yet their disagreements with primary coding were correlated. Shared interpretation errors and differences in decision rules are both possible explanations.

Agreement alone does not establish validity. Audits should sample unanimous decisions and disagreements in both directions. Human-supervised consensus screening \cite{joos2026filtration} and independent human validation \cite{chen2026llmreview} offer related approaches. Our finding is bounded by one corpus, one prompt and 21 directionally sampled cells.

\subsection{Whose interest the measure serves}

The importance of decision provenance becomes clearer once stakeholder interests are distinguished. An institution may prioritise retention and reportable indicators; a teacher may need insight into where a class is struggling, together with protection from surveillance of their own work; a learner may need support without stigmatising labels or the cost of permanent observation. An early-warning system can serve the first interest, burden the second and harm the third. Unless the record shows whose interests prevailed in choosing the measure of success, readers cannot assess whom the system ultimately serves. One paper in the corpus identifies this tension directly \cite{dollinger2019cocreation}.

\subsection{Boundaries of the argument}
Decision provenance concerns \emph{who} decided and \emph{when}; it does not establish \emph{which values} should prevail. The latter question requires separate treatment through value-sensitive design \cite{friedman2019vsd,chenzhu2019vsd} and lies beyond the scope of this paper.
Finally, we distinguish three properties that are often conflated. The procedural justice of a design process -- whether participants judge it fair even when their position does not prevail -- differs from its transparency -- whether participants can anticipate what will happen to their objections -- and from the usability of the resulting tool. Satisfaction may be a valid measure of the third property. Treating it as evidence of the first two allows a merely consultative process to appear successful.

\section{Limitations}
\label{sec:limits}

We code published accounts rather than underlying practices (Section~\ref{sec:caution}). Page limits constrain what authors can report and systematically disadvantage short papers. Publication norms may also discourage authors from reporting reversals and failures, biasing the reversal count downward. Candidates were identified through a regular expression rather than by reading all 908 records. The control assesses claims detectable in titles and abstracts, not claims confined to keywords or headings. Vocabulary beyond the pattern (e.g., descriptions of designing with teachers or students) can escape the filter; the retained corpus is not an exhaustive set.

Two of the eight commitments were coded in full. The remaining six carry only a binary attribution code. For conference proceedings articles, this code is based on targeted extraction of decision-attributing passages rather than an exhaustive reading of every section. The instrument is therefore more reliable for positive than for negative codes: an attribution located in an unexpected part of an article could be missed.
Eight of the 28 articles with initially negative C1 and C2 codes were re-checked against the full texts (16 codes); three codes in two articles were corrected. At the same correction rate, roughly eight further positives might be found among the 40 unchecked jointly negative C1/C2 cells; this is illustrative, not an estimate accounting for within-article dependence. Only one retained project concerns a generative system, so P1--P3 and P7 rely primarily on previous research.

The English-language corpus covers two venues, excluding adjacent HCI and CSCW work. The 2026 journal volume was incomplete at harvest; abstract wording reflects three indexing services and manual entry.

The framework is conceptual, and its completeness remains open to challenge (Section~\ref{sec:commitments}); the principles are warranted but not validated by an expert walkthrough or design experiment. The first author checked C5/C7 codes for 11 articles, and the second independently coded three items for eight articles, blind and without AI. With three overlapping articles, these initial checks covered 16/31; later adjudication was targeted, not independent validation. Agreement with the final codes was 4/8 (50\%) for success-measure type and 3/8 (37.5\%) for deployment authority. On reversal, the original four categories yielded no agreement: the coder used \textsc{not reported} where the protocol specified \textsc{none}. Merging these labels yielded 5/8 (62.5\%); binary agreement on whether a reversal was reported was 7/8, and the reversal count was unchanged (Section~\ref{sec:reversal}). The first author's historical adjudication of 17 disagreements identified nine coder errors, five codebook issues and three source ambiguities, none then attributed to primary coding. The second author worked without training or calibration. The codebook's two defects were distinguishing \emph{nothing changed} from \emph{nothing reported}, and forcing a single measure type when behavioural indicators and assessment scores co-occurred. Eight articles provide only a coarse reliability assessment; a stable chance-corrected estimate is not warranted. Later corrections resolve some inconsistencies; contextual attributions remain. The two reversal cases document stakeholder-induced design changes more clearly than reversal of a specific prior commitment.

\section{Conclusion}

Of 908 screened records from two venues, 56 matched the claim filter, and 31 met the eligibility criteria. In only four retained articles was success defined as an intended learning outcome. Ten were coded as having no identified success measure, and fourteen as not reporting who held authority over deployment. Two articles were coded as reporting stakeholder-induced reversals; the commitment-specific interpretation of these cases requires caution.

These findings indicate that published accounts often provide insufficient information to assess stakeholder decision authority. The proposed remedy is proportionate: a concise provenance statement recording when each stakeholder group entered, which commitments remained open, what changed as a result, and who had the authority to say no.

A second finding follows from how the review was conducted. Two API models, using the same fixed prompt, agreed with each other (70.2\%) more than with the partially human-verified primary coding (36.3--42.2\%). Some disagreements may reflect differences in coding rules; agreement is not a measure of validity. Reviews that delegate interpretive coding to models should therefore audit the judgments on which those models agree, not only those on which they differ.

\noindent\textbf{Author Contributions (CRediT).}
Anna Wróblewska: Conceptualisation, Methodology,
Investigation (lead), Data curation, Formal analysis,
Validation (lead), Supervision, Project administration,
Writing -- original draft, Writing -- review \& editing (lead).
Filip Kucia: Investigation (supporting),
Validation (supporting)%
.

\noindent\textbf{Funding.} This research received no specific funding.

\noindent\textbf{Data and Code Availability.} The coding protocol, prompts, bibliographic metadata, derived coding data and analysis scripts are available at \url{https://github.com/awroble/lak27-decision-provenance}. Article abstracts and verbatim evidence excerpts from source publications will not be publicly redistributed due to copyright considerations.

\printbibliography

\end{document}